\documentclass[runningheads]{llncs}

\usepackage[T1]{fontenc}
\usepackage[utf8]{inputenc}
\usepackage{amsmath,amssymb}
\usepackage{booktabs}
\usepackage{graphicx}
\usepackage{xcolor}
\usepackage{cite}
\usepackage{microtype}
\usepackage[colorlinks=true,linkcolor=blue!70!black,citecolor=blue!70!black,urlcolor=blue!70!black]{hyperref}

\newcommand{\F}{\mathbb{F}_2}
\newcommand{\ROL}{\mathrm{ROL}}
\newcommand{\wt}{\mathrm{wt}}
\newcommand{\kerop}{\ker}

\begin{document}

\title{Practical-Memory Algebraic Preimage Analysis of 6- and 7-Round SHA3-384 and 6-Round SHA3-512}
\titlerunning{Practical-Memory Preimage Analysis of Reduced SHA3-384 and SHA3-512}

\author{Liyuan Tang \and Lingyue Qin \and Xiaoyang Dong}
\authorrunning{L. Tang et al.}
\institute{Tsinghua University, Beijing, P.R. China\\
\email{tangly22@mails.tsinghua.edu.cn, \{qinly,xiaoyangdong\}@tsinghua.edu.cn}}

\maketitle

\begin{abstract}
Existing preimage constructions on round-reduced NIST FIPS~202 \texttt{SHA3-384} and \texttt{SHA3-512} either reach at most 4 rounds with modest memory or extend to 6--9 rounds via high-degree polynomial evaluation at the expense of uninstantiable memory ($2^{104.2}$ to $2^{320}$ bits). In this paper, we present practical-memory algebraic preimage evaluations for 6- and 7-round \texttt{SHA3-384} and 6-round \texttt{SHA3-512}. Combining a two-block 56-dimensional two-round linear subspace for \texttt{SHA3-384} ($C_0 = 128$ capacity bit conditions) and a single-block 128-dimensional one-round linear subspace for \texttt{SHA3-512} with $\chi_{R-1}^{-1}$ inversion across the first output row ($320$ bits) reduces the target filter equations to algebraic degree $D = 8$ (6-round \texttt{SHA3-384}) and $D = 16$ (7-round \texttt{SHA3-384} and 6-round \texttt{SHA3-512}). Using a horizontal single-register Fast M\"obius evaluator with sequential early exit, we obtain time complexity $2^{375.08}$ in $2^{34.35}$ bits ($2.56\text{ GiB}$) of memory for 6-round \texttt{SHA3-384}, and under a $256\text{ GiB}$ memory budget ($2^{40.98}$ bits $= 252.1\text{ GiB}$) we obtain $2^{380.57}$ for 7-round \texttt{SHA3-384} and $2^{508.55}$ for 6-round \texttt{SHA3-512}.

\end{abstract}

\section{Introduction}
\label{sec:intro}

Standardized by NIST as FIPS~PUB~202~\cite{FIPS202}, the SHA-3 hash family applies the sponge construction~\cite{KeccakRef} to the 24-round permutation \texttt{Keccak-}$f[1600]$. Among its four fixed-output instances, \texttt{SHA3-384} ($r = 832$, $c = 768$, $d = 384$) and \texttt{SHA3-512} ($r = 576$, $c = 1024$, $d = 512$) have the smallest rates: only $13$ of the $25$ lanes ($64$ bits per lane) are message-absorbable in \texttt{SHA3-384}, and only $9$ lanes in \texttt{SHA3-512}, leaving limited message degrees of freedom compared to \texttt{SHAKE128} ($21$ lanes) or \texttt{SHA3-224/256} ($18/17$ lanes).

\paragraph{Related Work.}
Preimage analyses of round-reduced SHA-3 and \texttt{Keccak} fall into two regimes:

\begin{enumerate}
  \item \textbf{Low-Round Structural and MitM Regime (2--4 Rounds).}
  Linear-structure and allocating methods~\cite{GLS16,LiSun19,HeLinYu22} keep the first 1--2 rounds affine by placing variables at non-adjacent positions of the 5-bit row S-box $\chi$ and invert $\chi^{-1}$ on complete output rows, solving 2- and 3-round \texttt{Keccak-384/512} and 4-round \texttt{Keccak-224/256}. For 4-round \texttt{Keccak-384} and \texttt{Keccak-512}, rotational cryptanalysis~\cite{Morawiecki12} and automated meet-in-the-middle (MitM) frameworks~\cite{QinEC23,QinZhao23} achieve complexities below $2^d$ with modest memory (Table~\ref{tab:main-results}), but these approaches do not extend beyond 4 rounds once three or more $\chi$ layers remain unlinearized.

  \item \textbf{High-Round Polynomial Evaluation Regime (6--9 Rounds).}
  When three or more $\chi$ layers remain active, intermediate and output bits have algebraic degree $D \in \{8, 16, 32, 64, 128, 256\}$. Following Bernstein's higher-order finite-difference note~\cite{Bernstein10}, Chang et al.~\cite{Chang14}, Fast Exhaustive Search (FES)~\cite{Bouillaguet10}, and polynomial-method evaluations~\cite{Dinur21}, high-round analyses evaluate $2^d$ candidate messages at a smaller amortized bit-operation cost per candidate than a full $R$-round evaluation. However, without an input linear subspace compatible with the narrow rates of \texttt{SHA3-384} and \texttt{SHA3-512}, Bernstein~\cite{Bernstein10} and Chang et al.~\cite{Chang14} worked at degrees $D = 32$ (6 rounds) and $D = 64$ (7 rounds), requiring $2^{104.2}$ to $2^{320}$ bits of memory. Practical-memory preimage analysis of \texttt{SHA3-384} and \texttt{SHA3-512} has therefore remained at 4 rounds.
\end{enumerate}

\begin{table}[t]
\centering
\caption{Preimage analyses on round-reduced \texttt{SHA3-384} / \texttt{Keccak-384} ($d=384$) and \texttt{SHA3-512} / \texttt{Keccak-512} ($d=512$).}
\label{tab:main-results}
\setlength{\tabcolsep}{5.2pt}
\resizebox{\linewidth}{!}{%
\begin{tabular}{@{}lcccccc@{}}
\toprule
Target / Reference & Rounds & Blocks & Deg.\ $D$ & Time $T$ & Memory (Bits) & Memory Size \\
\midrule
\texttt{Keccak-384}~\cite{Morawiecki12,QinZhao23} & 4 & 1--2 & --- & $\le 2^{378}$ & $\le 2^{68}$ & --- \\
\texttt{Keccak-384}~\cite{Chang14} / \cite{Bernstein10} & 6 & 1 & 32 & $2^{377.58}$ / $2^{378}$ & $2^{104.23}$ / $2^{176}$ & $> 10^{18}\text{ TiB}$ \\
\texttt{Keccak-384}~\cite{Chang14} / \cite{Bernstein10} & 7 & 1 & 64 & $2^{378.11}$ / $2^{379}$ & $2^{180.12}$ / $2^{320}$ & $> 10^{41}\text{ TiB}$ \\
\textbf{This work (\texttt{SHA3-384}, $K{=}56, P{=}13$)} & \textbf{6} & \textbf{2} & \textbf{8} & $\mathbf{2^{375.08}}$ & $\mathbf{2^{34.35}}$ & $\mathbf{2.56\textbf{ GiB}}$ \\
\textbf{This work (\texttt{SHA3-384}, $K{=}42, P{=}6$)}  & \textbf{7} & \textbf{2} & \textbf{16} & $\mathbf{2^{380.57}}$ & $\mathbf{2^{40.98}}$ & $\mathbf{252.1\textbf{ GiB}}$ \\
\midrule
\texttt{Keccak-512}~\cite{Morawiecki12} / \cite{QinEC23}$^{\dagger}$ & 4 & 1--2 & --- & $2^{506}$ / $2^{491}$ & Negl.\ / $2^{68}$ & --- \\
\texttt{Keccak-512}~\cite{Chang14} / \cite{Bernstein10} & 6 & 1 & 32 & $2^{505.58}$ / $2^{506}$ & $2^{104.23}$ / $2^{176}$ & $> 10^{18}\text{ TiB}$ \\
\textbf{This work (\texttt{SHA3-512}, $K{=}42, P{=}6$)}  & \textbf{6} & \textbf{1} & \textbf{16} & $\mathbf{2^{508.55}}$ & $\mathbf{2^{40.98}}$ & $\mathbf{252.1\textbf{ GiB}}$ \\
\bottomrule
\end{tabular}%
}
\par\vspace{2pt}
{\raggedright\scriptsize $^{\dagger}$Applies to a subset of $2^{455}$ digests with $57$ fixed output bits~\cite{QinEC23}.\par}
\end{table}

\paragraph{Our Contributions.}
We construct practical-memory algebraic preimage evaluations for 6- and 7-round NIST \texttt{SHA3-384} and 6-round NIST \texttt{SHA3-512} ($\mathrm{IV}=0^{1600}$, \texttt{0x86} padding; Table~\ref{tab:main-results}):
\begin{itemize}
  \item \textbf{Sponge-Compliant Input Linear Subspaces.}
  For two-block \texttt{SHA3-384}, leaving rate lane $(1,2)$ unpinned reduces the capacity constraints to two 64-bit column-internal XOR conditions on the first-block chaining value ($C_0 = 128$ bits) and yields a 56-dimensional two-round linear subspace $V_2$. For single-block \texttt{SHA3-512}, where the 9-lane rate limits two-round subspaces to dimension $\le 13$, we use a base-independent 128-dimensional one-round linear subspace $V_1$ with zero precomputation.
  \item \textbf{First-Row $\chi_{R-1}^{-1}$ Inversion and Single-Register Fast M\"obius Evaluation.}
  Inverting $\chi_{R-1}^{-1}$ on the complete first output row ($y=0$, $320$ bits) lowers the target filter polynomials to degree $D = 8$ (6-round \texttt{SHA3-384}) and $D = 16$ (7-round \texttt{SHA3-384} and 6-round \texttt{SHA3-512}). Splitting $K = (K-6) + 6$ within each coset avoids the $64\times$ table replication of cross-coset bit-slicing and evaluates 64 points per 64-bit word with sequential early exit, reaching $2.56\text{ GiB}$ on 6-round \texttt{SHA3-384} and $252.1\text{ GiB}$ on 7-round \texttt{SHA3-384} and 6-round \texttt{SHA3-512}.
\end{itemize}

\section{Preliminaries and Complexity Model}
\label{sec:prelim}

\paragraph{\texttt{Keccak-}$f[1600]$ and NIST SHA-3.}
The state of \texttt{Keccak-}$f[1600]$~\cite{FIPS202} is a $5 \times 5$ array of 64-bit lanes $S[x,y] \in \F^{64}$ ($x, y \in \mathbb{Z}_5$), indexed linearly as $L_\ell$ ($\ell = x + 5y$) with bit slice $z \in \mathbb{Z}_{64}$. Each round $R_i = \iota_i \circ \chi \circ \pi \circ \rho \circ \theta$ applies the linear layer $L = \pi \circ \rho \circ \theta$, the 5-bit row S-box $\chi$, and round-constant addition $\iota_i$:
\begin{align}
  \theta:\quad & C[x] = \textstyle\bigoplus_{y=0}^{4} S[x,y], \quad D[x] = C[x-1] \oplus \ROL_1(C[x+1]),\nonumber\\
               & S'[x,y] = S[x,y] \oplus D[x], \label{eq:theta}\\
  \pi \circ \rho:\quad & B[y,\; (2x + 3y) \bmod 5] = \ROL_{\rho_{x,y}}\!\bigl(S'[x,y]\bigr), \label{eq:pirho}\\
  \chi:\quad & S_{\mathrm{next}}[x', y'] = B[x', y'] \oplus \bigl(\neg B[x'+1, y'] \land B[x'+2, y']\bigr), \label{eq:chi}
\end{align}
followed by $S_{\mathrm{next}}[0,0] \leftarrow S_{\mathrm{next}}[0,0] \oplus \mathrm{RC}_i$, with column indices modulo $5$. In $\theta$, the same mask $D[x]$ is added to all five lanes of column $x$, and any perturbation $\Delta S$ with $\bigoplus_{y=0}^4 \Delta S[x,y] = 0$ ($\forall x$) satisfies $\Delta S \in \kerop(\theta)$. In $\chi$, multiplications occur only between adjacent cells $(B[x'+1,y'], B[x'+2,y'])$ in the same row, and $\chi: \F^5 \to \F^5$ on a complete row is invertible.

In $R$-round NIST SHA-3 ($\mathrm{IV} = 0^{1600}$), choosing the final message block of length $r/8 - 1$ bytes places the domain suffix \texttt{01} and \texttt{10*1} pad into the single byte \texttt{0x86} at slices $z \in \{56,\dots,63\}$ of lane $L_{r/64 - 1}$:
\begin{itemize}
  \item \textbf{\texttt{SHA3-384}} ($r = 832$, $c = 768$, $d = 384$): a 207-byte two-block message $M_1 \parallel M_2$ ($104 + 103$ bytes) computes $H_1 = \mathrm{Keccak}_R(M_1 \parallel 0^{768})$, forms the second-block input $S_0$ by XORing $M_2 \parallel \mathtt{0x86}$ into rate lanes $L_0..L_{12}$ of $H_1$ while keeping capacity lanes $L_{13}..L_{24}$ equal to $H_1$, and outputs $L_0..L_5$ of $S_R = \mathrm{Keccak}_R(S_0)$.
  \item \textbf{\texttt{SHA3-512}} ($r = 576$, $c = 1024$, $d = 512$): a 71-byte single-block message forms $S_0$ from $\mathrm{IV}=0^{1600}$ with \texttt{0x86} at the top byte of $L_8=(3,1)$ ($568$ free message bits, $S_0[L_9..L_{24}] = 0$) and outputs $L_0..L_7$ of $S_R = \mathrm{Keccak}_R(S_0)$.
\end{itemize}

\paragraph{ANF and Bit-Operation Complexity Model.}
A Boolean function $f: \F^K \to \F$ of algebraic degree $\le D$ has Algebraic Normal Form $f(u) = \bigoplus_{|S| \le D} a_S \prod_{i \in S} u_i$ with at most $M(K, D) := \sum_{j=0}^{\min(K,D)} \binom{K}{j}$ coefficients, recovered via binary M\"obius inversion:
\begin{equation}
\label{eq:mobius}
  a_S = \bigoplus_{T \subseteq S} f(\mathbf{1}_T), \qquad \forall\, |S| \le D,
\end{equation}
where $\mathbf{1}_T \in \F^K$ has support $T$. Following~\cite{Bernstein10,Chang14,Dinur21}, evaluating an expected $2^d$ candidate messages at an amortized cost of $C_{\mathrm{pt}}$ Boolean operations (\texttt{XOR}, \texttt{AND}, \texttt{OR}, \texttt{NOT}) per candidate---including interpolation, M\"obius transforms, Gray-code updates, and full $R$-round checks on all $2^{-P}$ survivors---yields equivalent time complexity $T = 2^d \cdot (C_{\mathrm{pt}} / G_R)$. From~\eqref{eq:theta}--\eqref{eq:chi}, one round of \texttt{Keccak-}$f[1600]$ costs $3{,}200$ XORs in $\theta$ ($1{,}280 + 320 + 1{,}600$, while $\rho, \pi$ are wire permutations) and $4{,}800$ operations in $\chi$ ($1{,}600$ each of \texttt{NOT}, \texttt{AND}, \texttt{XOR}), giving $G_{\mathrm{round}} = 8{,}000$ operations ($G_6 = 48{,}000$, $G_7 = 56{,}000$) and $8{,}000(R-1) + 3{,}200$ operations for $R-1$ rounds plus $L_{R-1}$.

\section{Unified Algebraic Preimage Framework}
\label{sec:method}

\begin{figure}[t]
  \centering
  \includegraphics[width=0.96\linewidth]{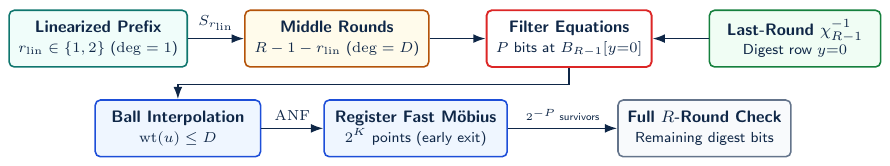}
  \caption{Unified algebraic preimage framework for round-reduced \texttt{SHA3-384} ($r_{\mathrm{lin}} = 2$) and \texttt{SHA3-512} ($r_{\mathrm{lin}} = 1$), meeting at $B_{R-1}[y=0]$ with degree $D = 2^{R - 1 - r_{\mathrm{lin}}}$.}
  \label{fig:pipeline}
\end{figure}

Figure~\ref{fig:pipeline} outlines our framework for $R$-round \texttt{SHA3-384} ($r_{\mathrm{lin}} = 2$) and \texttt{SHA3-512} ($r_{\mathrm{lin}} = 1$). Candidate messages are partitioned into affine cosets of a $K$-dimensional subspace over which the first $r_{\mathrm{lin}}$ rounds remain affine ($\deg S_{r_{\mathrm{lin}}} = 1$). Meeting the inverted first output row $B_{R-1}^*[y=0]$ after $R - 1 - r_{\mathrm{lin}}$ middle rounds produces $P$ filter polynomials of degree $D = 2^{R - 1 - r_{\mathrm{lin}}}$, which are interpolated on the Hamming ball $\wt(u) \le D$ and evaluated across $2^K$ points per coset.

\subsection{First-Row $\chi_{R-1}^{-1}$ Inversion and Filter Width $P$}
\label{subsec:step1}

\begin{figure}[t]
  \centering
  \includegraphics[width=0.96\linewidth]{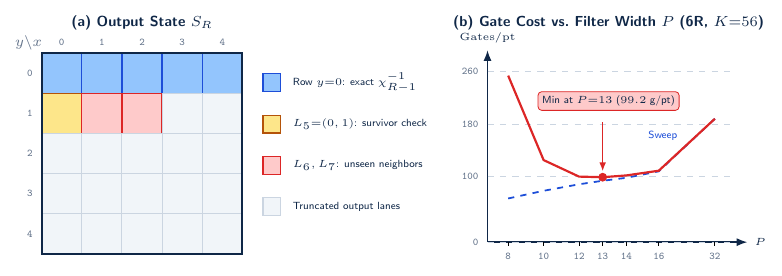}
  \caption{\textbf{(a)} Output state $S_R$ of \texttt{SHA3-384}: blue cells ($y=0$, $L_0..L_4$) invert via $\chi_{R-1}^{-1}$; amber $L_5=(0,1)$ is checked on survivors because unseen red lanes $L_6, L_7$ prevent $\chi^{-1}$ on row $y=1$; gray cells are truncated. (In \texttt{SHA3-512}, $L_5..L_7$ are output while unseen $L_8, L_9$ likewise block $\chi^{-1}$ on row $y=1$.) \textbf{(b)} Gate cost versus filter width $P$ for 6-round \texttt{SHA3-384} ($K=56, D=8$), minimized at $P=13$.}
  \label{fig:output-sr}
\end{figure}

Given a target digest $Y$, the first five output lanes $Y_0,\dots,Y_4$ ($S_R[0,0],\dots,\allowbreak S_R[4,0]$) cover row $y = 0$ ($320$ bits; blue cells in Figure~\ref{fig:output-sr}a). Setting $Y'_0 = Y_0 \oplus \mathrm{RC}_{R-1}$ and applying $\chi^{-1}$ slice-by-slice yields $320$ target bits before $\chi_{R-1}$:
\begin{equation}
\label{eq:chi-inv}
  B_{R-1}^*[x, 0, z] = \chi^{-1}\!\bigl(Y'_0[z],\, Y_1[z],\, Y_2[z],\, Y_3[z],\, Y_4[z]\bigr)_x, \qquad x \in \mathbb{Z}_5,\; z \in \mathbb{Z}_{64}.
\end{equation}

Output lanes in row $y = 1$ ($L_5$ in \texttt{SHA3-384}, or $L_5..L_7$ in \texttt{SHA3-512}) cannot be inverted via $\chi^{-1}$ due to truncated lanes in the same row, and interpolating them directly would double the degree to $2D$. We therefore form $P$ degree-$D$ filter equations $f_p(u) := B_{R-1}(S_0(u))_p \oplus B_{R-1,p}^* = 0$ ($p=1,\dots,P$) from $P$ bits of $B_{R-1}^*[y=0]$, and run a full $R$-round evaluation on the $2^{-P}$ surviving candidates to check the remaining digest bits. Balancing the linear growth of outer updates ($\approx 5 P$ gates/pt at $D=8$) against $G_R / 2^P$ survivor verification yields a unique optimum at $P = 13$ for 6-round \texttt{SHA3-384} (Figure~\ref{fig:output-sr}b), while a $256\text{ GiB}$ memory budget at $K = 42, D = 16$ ($42.02\text{ GiB}$ per filter bit) selects $P = 6$ ($252.1\text{ GiB}$).

\subsection{Input Linear Subspaces for \texttt{SHA3-384} and \texttt{SHA3-512}}
\label{subsec:step2}

\begin{figure}[t]
  \centering
  \includegraphics[width=0.92\linewidth]{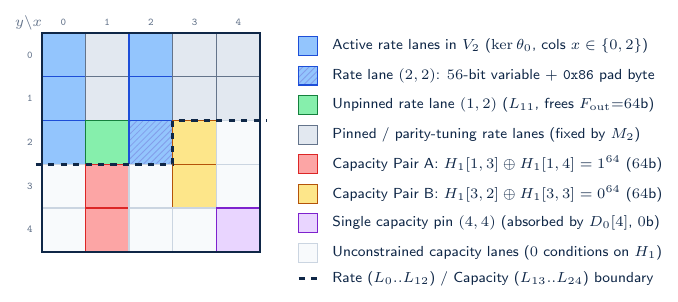}
  \caption{Second-block $5\times 5$ input state $S_0$ of \texttt{SHA3-384} (dashed line separates rate $L_0..L_{12}$ from capacity $L_{13}..L_{24}$). Blue: active $V_2$ lanes in $\kerop(\theta_0)$ (hatched $(2,2)$ holds 56 variable bits plus \texttt{0x86}); green: unpinned rate lane $(1,2)$; slate: pinned/parity rate lanes solved by $M_2$; red/amber: the two column-internal capacity XOR pairs on $H_1$ (Pair~A in $x=1$, Pair~B in $x=3$); purple: single capacity pin $(4,4)$ absorbed by $D_0[4]$; gray: unconstrained capacity lanes.}
  \label{fig:input-s0}
\end{figure}

\begin{figure}[t]
  \centering
  \includegraphics[width=0.84\linewidth]{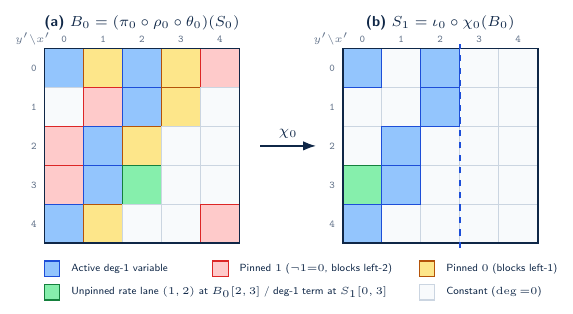}
  \caption{Round-1 $5\times 5$ state evolution for \texttt{SHA3-384}. \textbf{(a)} In $B_0$, blue active variables are flanked by red $1$-pins ($\neg 1 = 0$) and amber $0$-pins, while green $(2,3)$ is the unpinned constant from rate lane $(1,2)$. \textbf{(b)} After $\chi_0$, all active degree-1 lanes of $S_1$ (blue, plus green $(0,3)$) lie inside columns $x' \in \{0,1,2\}$.}
  \label{fig:round1}
\end{figure}

\paragraph{Two-Round Subspace $V_2$ for \texttt{SHA3-384} ($\dim V_2 = 56$, $C_0 = 128$ bits).}
In the second block $M_2$ ($824$ free bits across $L_0..L_{12}$, with \texttt{0x86} fixed at the top byte of $(2,2)$; Figure~\ref{fig:input-s0}), we restrict dynamic perturbations $\Delta S_0$ to the six rate lanes $(x,y) \in \{0,2\} \times \{0,1,2\}$ ($376$ free bits) with zero column parity:
\begin{equation}
  \Delta S_0[0,0] \oplus \Delta S_0[0,1] \oplus \Delta S_0[0,2] = 0, \qquad
  \Delta S_0[2,0] \oplus \Delta S_0[2,1] \oplus \Delta S_0[2,2] = 0.
\end{equation}
This imposes $128$ linear equations, splitting the $824$ free bits of $M_2$ into a $248$-dimensional perturbation space $\Delta S_0 \in \kerop(\theta_0)$ (which leaves $C_0[x]$ and $D_0[x]$ invariant) and $824 - 248 = 576$ base-state bits ($128$ column-parity bits $C_0[0], C_0[2]$ plus $448$ bits in rate columns $x \in \{1,3,4\}$). Under $\pi_0(x,y) = (y,\; 2x+3y \bmod 5)$, the six active lanes map to non-adjacent positions in every row of $B_0$ (blue cells in Figure~\ref{fig:round1}a: $(0,0), (2,0)$ in row $0$, and $(2,1), (1,2), (1,3), (0,4)$), so $\chi_0$ produces no variable-by-variable products.

\begin{figure}[t]
  \centering
  \includegraphics[width=0.84\linewidth]{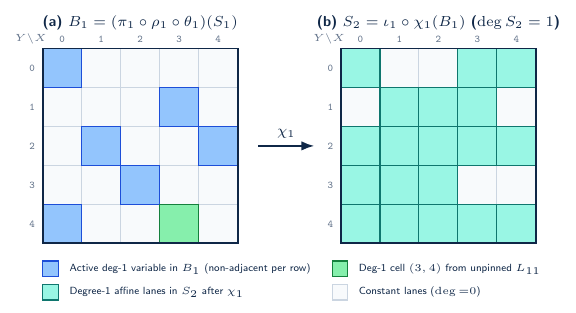}
  \caption{Round-2 $5\times 5$ state evolution under $\Delta S_1 \in \kerop(\theta_1)$ ($\dim V_2 = 56$). \textbf{(a)} In $B_1$, the seven active degree-1 lanes (six blue plus green $(3,4)$) are pairwise non-adjacent in every row. \textbf{(b)} After $\chi_1$, all active lanes of $S_2$ (teal) remain degree-1 affine functions on $V_2$, while gray lanes are constants.}
  \label{fig:round2}
\end{figure}

By~\eqref{eq:chi}, an active variable at $B_0[u, y']$ multiplies $B_0[u+1, y']$ in $S_1[u-1, y']$ and $\neg B_0[u-1, y']$ in $S_1[u-2, y']$. Pinning right neighbors to $0^{64}$ (amber cells in Figure~\ref{fig:round1}a) and left neighbors to $1^{64}$ (red cells) cancels these products. In row $y'=0$, $(0,0)$ and $(2,0)$ share neighbor $(1,0)$: setting $B_0[1,0] = 0^{64}$ blocks $(0,0)$ from $(4,0)$ while $(\neg B_0[1,0]) \land B_0[2,0]$ enters $S_1[0,0]$ inside column $x'=0$. Moreover, leaving $B_0[2,3]$ (green cell in Figure~\ref{fig:round1}a, from rate lane $(1,2)$) unpinned injects only an affine term into $S_1[0,3]$ (green cell in Figure~\ref{fig:round1}b), which also lies in column $x'=0$. Hence $10$ pinned lanes suffice to keep columns $x' \in \{3,4\}$ of $S_1$ constant.

Mapped back to $S_0[x,y] \oplus D_0[x] \in \{0^{64}, 1^{64}\}$, five pins lie in rate lanes $(1,0), (4,0), (1,1), (3,1), (4,1)$ and five lie in capacity lanes:
\begin{itemize}
  \item \textbf{Column $x=4$:} one pin at $(4,4)$ ($H_1[4,4] \oplus D_0[4] = 1^{64}$, purple cell in Figure~\ref{fig:input-s0}), absorbed by $D_0[4]$ with zero conditions on $H_1$.
  \item \textbf{Column $x=3$:} two pins at $(3,2), (3,3)$ sharing $D_0[3]$ (amber Pair~B, both $0^{64}$), yielding $64$ conditions $H_1[3,2] \oplus H_1[3,3] = 0^{64}$.
  \item \textbf{Column $x=1$:} two pins at $(1,3)$ ($0^{64}$) and $(1,4)$ ($1^{64}$) sharing $D_0[1]$ (red Pair~A), yielding $64$ conditions $H_1[1,3] \oplus H_1[1,4] = 1^{64}$.
\end{itemize}
These $640$ linear pin equations over the $576$ base-state bits of $M_2$ have exact rank $512$: once $H_1$ satisfies the $C_0 = 640 - 512 = 128$ capacity conditions above, $576 - 512 = 64$ outer base bits (fixing $B_0[2,3]$) remain free alongside the $248$-dimensional $\kerop(\theta_0)$ space ($2^{312}$ valid $M_2$ per $M_1$). Covering $2^{384}$ messages requires $2^{384-312} = 2^{72}$ valid first blocks, costing $2^{72} \times 2^{128} = 2^{200} \ll 2^{375.08}$.

In Round~2, for each fixed $(H_1, B_0[2,3])$, enforcing $\Delta S_1 \in \kerop(\theta_1)$ across active columns $x' \in \{0,1,2\}$ imposes $192$ linear constraints on the $248$-dimensional $\kerop(\theta_0)$ space, partitioning the $2^{248}$ messages into $2^{192}$ affine cosets of a single \textbf{56-dimensional subspace $V_2$}. Under $\pi_1$, the seven active lanes of $S_1$ map in $B_1$ (Figure~\ref{fig:round2}a) to $(0,0)$, $(3,1)$, $\{1,4\}$ (row $2$), $(2,3)$, and $\{0,3\}$ (row $4$). Because $\{1,4\}$ and $\{0,3\}$ both have circular distance $2 \bmod 5$, no active cells are adjacent in $B_1$, and $\deg S_2 = 1$ on $V_2$ (Figure~\ref{fig:round2}b).

\paragraph{One-Round Subspace $V_1$ for \texttt{SHA3-512} ($\dim V_1 = 128$, Single Block).}
In \texttt{SHA3-512} ($9$ rate lanes $L_0..L_8$), row $y=2$ lies in the capacity, leaving at most two rate lanes ($y \in \{0,1\}$) per column; enforcing $\Delta S_0 \in \kerop(\theta_0)$ scatters variables across distinct columns of $S_1$ and limits two-round subspaces to dimension $\le 13$. Instead, on a 71-byte single-block message ($568$ free bits), we use the base-independent one-round subspace
\begin{equation}
\label{eq:v1-512}
  V_1 := \mathrm{span}\bigl\{\, e(x,0,z) \oplus e(x,1,z) \;:\; x \in \{0, 2\},\; z \in \mathbb{Z}_{64} \,\bigr\}, \qquad \dim V_1 = 128,
\end{equation}
where $e(x,y,z)$ is the unit bit vector at lane $(x,y)$, slice $z$. Every vector in $V_1$ lies in $\kerop(\theta_0)$ and maps under $\pi_0$ to $(0,0), (1,3), (0,4), (1,2)$ in $B_0$ (at most one active cell per row), giving $\deg S_1 = 1$ on all $2^{568-128} = 2^{440}$ single-block cosets ($2^{568} \gg 2^{512}$).

\subsection{Middle-Round Degree and Single-Register Fast M\"obius Sweep}
\label{subsec:step3}

Across the $R - 1 - r_{\mathrm{lin}}$ middle rounds, each $\chi$ layer doubles the algebraic degree, giving $D = 2^{R - 1 - r_{\mathrm{lin}}}$ ($D = 8$ for 6-round \texttt{SHA3-384}; $D = 16$ for 7-round \texttt{SHA3-384} and 6-round \texttt{SHA3-512}). By~\eqref{eq:mobius}, interpolating all $P$ filter polynomials queries $(R-1\text{ rounds} + L_{R-1})$ on the $M(K, D)$ inputs of weight $\le D$, followed by an in-ball partial M\"obius transform ($P \sum_{j=1}^{D} j \binom{K}{j}$ XORs) and register setup ($P \cdot M(K,D)$ operations).

To evaluate all $2^K$ points of a coset without the $64\times$ table replication of cross-coset bit-slicing, we split $K = (K - 6) + 6$, packing $2^6 = 64$ consecutive inner points into one 64-bit word:
\begin{enumerate}
  \item \textbf{Memory:} Storing at outer BRGC level $r \in \{0,\dots,D\}$ the restricted 6-variable inner ANF polynomials of degree $\le D - r$ uses $\sum_{r=0}^{D} \binom{K-6}{r} M(6, D-r)\allowbreak = M(K, D)$ bits per filter polynomial by Vandermonde's identity ($P \cdot M(K, D)$ bits in total, where $M(6, d) = 0$ for $d < 0$).
  \item \textbf{Outer BRGC Updates:} Along a $(K-6)$-bit Binary Reflected Gray Code~\cite{Bouillaguet10}, at step $t \in \{1,\dots,2^{K-6}-1\}$, derivative level $r \in \{1,\dots,D\}$ updates whenever $\wt(t) \ge r$, XORing $M(6, D-r)$ bits per polynomial. Since $\frac{1}{64}\sum_{r=1}^{D} M(6, D-r) = D - 3$ for $D \ge 6$, the amortized outer update cost is
  \begin{equation}
  \label{eq:outer-avg}
    C_{\mathrm{outer}} = \frac{P}{64} \sum_{r=1}^{D} \Pr[\wt(t) \ge r]\, M(6, D-r) \le (D - 3) P \quad \text{gates/pt}.
  \end{equation}
  \item \textbf{Sequential Early-Exit Register Butterfly:} A 6-variable fast M\"obius butterfly on a 64-bit word evaluates one polynomial across 64 points in $6 \times 32 = 192$ XORs ($3$ gates/pt). Evaluating $k = 1,\dots,P$ sequentially and accumulating $\mathrm{acc} \leftarrow \mathrm{acc} \lor w_k$ ($1$ OR gate/pt for $k \ge 2$), candidate $b \in \{0,\dots,63\}$ survives iff bit $b$ of $\mathrm{acc}$ is $0$. We terminate the inner loop as soon as $\mathrm{acc} = \mathtt{0xFFFFFFFFFFFFFFFF}$; thus polynomial $k \ge 2$ is transformed only with probability $1 - (1 - 2^{-(k-1)})^{64}$, costing
  \begin{equation}
  \label{eq:inner-lazy}
    C_{\mathrm{inner}} = 3 + 4 \sum_{k=2}^{P} \Bigl(1 - \bigl(1 - 2^{-(k-1)}\bigr)^{64}\Bigr) \quad \text{gates/pt}
  \end{equation}
  ($28.31$ gates/pt at $P = 13$, $22.41$ gates/pt at $P = 6$), followed by full $R$-round verification on any remaining $0$-bits ($G_R / 2^P$ gates/pt).
\end{enumerate}

\section{Applications to Round-Reduced SHA3-384 and SHA3-512}
\label{sec:applications}

\subsection{6-Round NIST \texttt{SHA3-384} ($K = 56, D = 8, P = 13$)}
\label{subsec:6r}

Using the full 56-dimensional subspace $V_2$ ($K = 56, D = 8$) at the optimal filter width $P = 13$:
\begin{itemize}
  \item \textbf{Memory:} $M(56, 8) = 1{,}689{,}096{,}334 \approx 2^{30.65}$ coefficients across $P = 13$ polynomials occupy $13 \times M(56,8) = 21{,}958{,}252{,}342$ bits $= \mathbf{2^{34.35}\text{ bits}}$ ($\mathbf{2.56\text{ GiB}}$; or $285.8\text{ MiB}$ and $T = 2^{375.09}$ at $K = 43$).
  \item \textbf{Time:} Per candidate message in $\F^{56}$,
  \begin{align*}
    C_{\mathrm{interp}} &= \frac{M(56,8)(5{\cdot}8000{+}3200) + 13\sum_{j=0}^{8}(j{+}1)\binom{56}{j}}{2^{56}} = 0.0011\text{ g/pt},\\
    C_{\mathrm{outer}}  &= 65.00\text{ g/pt},\; C_{\mathrm{inner}} = 28.31\text{ g/pt},\; C_{\mathrm{surv}} = 48{,}000 / 2^{13} = 5.86\text{ g/pt},
  \end{align*}
  totaling $\mathbf{C_{\mathrm{pt}} = 99.17\text{ gates/pt}}$ versus $G_6 = 48{,}000$ gates ($484.0\times$ speedup). Across $2^{384-56} = 2^{328}$ cosets (plus first-block precomputation $2^{200}$), total time complexity is $T = 2^{384} \cdot (99.17 / 48{,}000) = \mathbf{2^{375.08}}$ (Table~\ref{tab:p-curve}).
\end{itemize}

\begin{table}[t]
\centering
\caption{Sensitivity of 6-round \texttt{SHA3-384} complexity to filter width $P$ at $K = 56$ ($D = 8$, $G_6 = 48{,}000$).}
\label{tab:p-curve}
\setlength{\tabcolsep}{6.0pt}
\resizebox{\linewidth}{!}{%
\begin{tabular}{@{}ccccccc@{}}
\toprule
Filter Bits $P$ & Poly.\ Sweep & Survivor Check & Total $C_{\mathrm{pt}}$ & Speedup & Time $T$ & Memory \\
\midrule
$8$   & $66.53$ g  & $187.50$ g & $254.03$ g & $189.0\times$ & $2^{376.44}$ & $1.57\text{ GiB}$ \\
$11$  & $83.13$ g  & $23.44$ g  & $106.57$ g & $450.4\times$ & $2^{375.18}$ & $2.16\text{ GiB}$ \\
$12$  & $88.25$ g  & $11.72$ g  & $99.97$ g  & $480.1\times$ & $2^{375.09}$ & $2.36\text{ GiB}$ \\
$\mathbf{13}$ & $\mathbf{93.31}$ \textbf{g} & $\mathbf{5.86}$ \textbf{g} & $\mathbf{99.17}$ \textbf{g} & $\mathbf{484.0\times}$ & $\mathbf{2^{375.08}}$ & $\mathbf{2.56\textbf{ GiB}}$ \\
$14$  & $98.35$ g  & $2.93$ g   & $101.28$ g & $474.0\times$ & $2^{375.11}$ & $2.75\text{ GiB}$ \\
$16$  & $108.37$ g & $0.73$ g   & $109.10$ g & $440.0\times$ & $2^{375.22}$ & $3.15\text{ GiB}$ \\
$32$  & $188.38$ g & $<0.01$ g  & $188.38$ g & $254.8\times$ & $2^{376.01}$ & $6.29\text{ GiB}$ \\
\bottomrule
\end{tabular}%
}
\end{table}

\subsection{7-Round NIST \texttt{SHA3-384} ($K = 42, D = 16, P = 6$)}
\label{subsec:7r}

For 7 rounds ($D = 16$, $G_7 = 56{,}000$ gates), retaining the two-block subspace $V_2$ ($\dim V_2 = 56$) under a $256\text{ GiB}$ memory budget selects $K = 42$ and $P = 6$:
\begin{itemize}
  \item \textbf{Memory:} $M(42, 16) = 360{,}967{,}833{,}240 \approx 2^{38.39}$ coefficients across $P = 6$ polynomials require $\mathbf{2^{40.98}\text{ bits}}$ ($\mathbf{252.1\text{ GiB}}$).
  \item \textbf{Time:} Interpolation ($6\text{ rounds} + L_6$, $51{,}200$ gates per sample) and in-ball M\"obius transforms cost $4{,}210.11$ g/pt, outer BRGC updates~\eqref{eq:outer-avg} cost $77.51$ g/pt, inner evaluation~\eqref{eq:inner-lazy} costs $22.41$ g/pt, and 7-round survivor checks cost $56{,}000 / 64 = 875.00$ g/pt, giving $\mathbf{5{,}185.03\text{ gates/pt}}$ ($10.80\times$ speedup) and $\mathbf{T = 2^{380.57}}$. (At full $K = 56, P = 12$, complexity reaches $T = 2^{376.16}$ in $2^{49.50}$ bits.)
\end{itemize}

\subsection{6-Round NIST \texttt{SHA3-512} ($K = 42, D = 16, P = 6$)}
\label{subsec:512}

Using the 71-byte single-block one-round subspace $V_1$~\eqref{eq:v1-512} ($\dim V_1 = 128$, $D = 16$, $G_6 = 48{,}000$ gates) under the same $256\text{ GiB}$ memory budget ($K = 42$, $P = 6$, $\mathbf{2^{40.98}\text{ bits}} = \mathbf{252.1\text{ GiB}}$):
\begin{itemize}
  \item \textbf{Time:} Interpolation ($5\text{ rounds} + L_5$, $43{,}200$ gates per sample) and in-ball M\"obius transforms cost $3{,}553.51$ g/pt, outer BRGC updates cost $77.51$ g/pt, inner evaluation costs $22.41$ g/pt, and 6-round survivor checks cost $48{,}000 / 64 = 750.00$ g/pt, giving $\mathbf{4{,}403.43\text{ gates/pt}}$ ($10.90\times$ speedup) and $\mathbf{T = 2^{508.55}}$ (or $40.1\text{ GiB}$ and $T = 2^{509.72}$ at $K = 38$). With larger memory at $K = 64, P = 12$, complexity reaches $\mathbf{T = 2^{504.08}}$ in $2^{52.93}$ bits, improving upon Chang et al.~\cite{Chang14} ($2^{505.58}$, $2^{104.23}$ bits) in both time and memory.
\end{itemize}

\paragraph{Experimental Verification.}
We implemented the subspace generators and single-register Fast M\"obius evaluator in C++ on full 1600-bit \texttt{Keccak-}$f[1600]$, confirming rank $512/640$ ($\dim V_2 = 56$) for two-block \texttt{SHA3-384}, zero one-round nonlinearity across all $\binom{128}{2} = 8{,}128$ basis pairs of $V_1$ for \texttt{SHA3-512}, vanishing 9th-order ($D=8$) and 17th-order ($D=16$) discrete derivatives, and end-to-end preimage recovery on reduced subspaces ($K=22$ for 6- and 7-round \texttt{SHA3-384} and $K=23$ for 6-round \texttt{SHA3-512}).

\section{Conclusion}
\label{sec:conclusion}

Combining sponge-compliant linear subspaces ($\dim V_2 = 56$ with $C_0 = 128$ capacity bit conditions for two-block \texttt{SHA3-384}, and $\dim V_1 = 128$ for single-block \texttt{SHA3-512}), first-row $\chi_{R-1}^{-1}$ inversion, and a single-register Fast M\"obius evaluator extends practical-memory algebraic preimage analysis from 4 rounds to 6 rounds ($T = 2^{375.08}$, $2.56\text{ GiB}$) and 7 rounds ($T = 2^{380.57}$, $252.1\text{ GiB}$) on NIST \texttt{SHA3-384}, and to 6 rounds ($T = 2^{508.55}$, $252.1\text{ GiB}$) on NIST \texttt{SHA3-512}.

\bibliographystyle{splncs04}
\bibliography{refs}

\end{document}